\documentclass[conference]{IEEEtran}
\IEEEoverridecommandlockouts

\usepackage{cite}
\usepackage{amsmath,amssymb,amsfonts}
\usepackage{graphicx}
\usepackage{textcomp}
\usepackage{xcolor}
\usepackage{bm}
\usepackage{url}
\usepackage{booktabs}
\usepackage{balance}

\newtheorem{theorem}{Theorem}
\newtheorem{lemma}{Lemma}
\newtheorem{proposition}{Proposition}

\newtheorem{assumption}{Assumption}

\graphicspath{{idpp_paper_figures/}}

\def\BibTeX{{\rm B\kern-.05em{\sc i\kern-.025em b}\kern-.08em
    T\kern-.1667em\lower.7ex\hbox{E}\kern-.125emX}}

\begin{document}


\title{Incremental Lyapunov Optimization for Queue Dispersion Aware Dynamic Power Allocation\\ in Wireless Networks}

\author{\IEEEauthorblockN{
Madan Mohan Rayguru, Narges Golmohammadi, Sabur Baidya}
\IEEEauthorblockA{\textit{LARRI, University of Louisville}\\
Louisville, KY, USA\\
Email: \{madanmohan.rayguru, narges.golmohammadi, sabur.baidya\}@louisville.edu}
\IEEEauthorblockA{}
}

\maketitle

\begin{abstract}
The conventional Lyapunov-based drift-plus-penalty (DPP) framework is a standard tool for stabilizing stochastic networks and optimizing power and resource allocation in wireless networks. It acts on network queue backlogs, but in modern wireless networks supporting heterogeneous applications, imbalances may persist across user slices, links, or edge servers. We introduce a novel Incremental Drift Plus Penalty (IDPP) framework for optimal power allocation. The method modifies the standard DPP protocol to track both total backlog and queue imbalance. IDPP adds a tunable term that can reweight queue imbalance according to service level, channel quality, traffic class, and other factors, thereby helping the scheduler address both requirements. For a channel-weighted shared-budget network, we prove that the resulting IDPP policy preserves strong queue stability and the usual cost gap while bounding the long-term average variation among normalized queues under an incremental slack condition. We further show that IDPP can be decomposed into equivalent inter-slice and intra-slice variational components for large sliced networks, reducing computational burden. In addition, we extend IDPP to smooth nonlinear separation measures directly related to certain fairness indexes. Simulation results demonstrate the capability of the proposed framework under different scenarios.

\end{abstract}

\vspace{-0.2mm}
\begin{IEEEkeywords}
Stochastic network optimization, Lyapunov drift-plus-penalty, incremental Lyapunov analysis, queue dispersion.
\end{IEEEkeywords}

\vspace{-3mm}
\section{Introduction}
\label{sec:introduction}
\vspace{-1mm}
Modern wireless and edge networks must support heterogeneous traffic over shared radio resources, ranging from broadband data flows to latency sensitive control, sensing, and computation offloading traffic~\cite{wei2024radio,zhao2022radio}. In such systems, transmit power is often a central control variable because it directly affects link capacity, interference, energy consumption, and the rate at which user queues are served~\cite{yang2024queue, zhou2023queueing}. However, power allocation decisions are inherently coupled across users and services, e.g., increasing power for one link can improve its immediate service rate, but may also increase interference, consume more energy, and reduce the effective service opportunities available to other queues. Therefore, dynamic power allocation must balance throughput maximization with queue stability and congestion fairness across competing flows. This motivates queue aware power control policies that adapt to both wireless channel conditions and the evolving backlog distribution in the network.

Queue aware power or resource allocation is commonly built on Max-Weight and Lyapunov drift-plus-penalty (DPP) methods. Max-Weight established throughput-optimal scheduling for constrained queueing networks, while DPP brought time-average costs and utilities into the same drift-based framework \cite{tassiulas1992,neely2010,georgiadis2006}. Related work has studied generalized switches, input queued switches, and back pressure routing in multihop wireless networks \cite{stolyar2004,maguluri2016,ying2011}, and fluid limit methods have provided another route to stability in multiclass queueing systems \cite{dai1995}. In all of these settings, however, the queue vector mainly serves as 
weights for selecting a feasible action.

The issues of the aggregate view becomes more clear in the heterogeneous network systems. Network slicing divides shared radio and cloud resources among services with different latency, throughput, and isolation needs \cite{leconte2018,papa2019}. For example, in mobile edge computing, transmission and computation queues are coupled together, since offloading removes work from one place and creates it in another \cite{mao2016}. Fairness in allocation is usually handled through concave utilities, pricing, admission control, or virtual queues \cite{kelly1998,eryilmaz2006,neely2008fairness}, while age or deadline based scheduling focuses on freshness and timing \cite{kaul2012aoi,nakahira2023minimal}. These approaches are useful, but they do not directly describe how unevenly the physical backlog is spread at a given operating point.

\vspace{-2mm}
\subsection{Relation to Prior Work}
Numerous extensions of Max-Weight and DPP adjust the underlying queue weights while preserving fundamental stability guarantees. For example, generalized max-weight algorithms adopt nonlinear queue weightings, whereas perturbed DPP approaches modify the queue pressure metrics to boost utility optimization or prevent system operation in unfavorable states\cite{walton2013maxweight,huang2011pmw}. Rather than targeting queue length dispersion directly, regular-service scheduling incorporates the elapsed time since a queue was last served to explicitly bound service gaps \cite{li2015regular}. More recent work on one step quadratic drift has produced finite time bounds for total queue length \cite{liu2025lyapopt}. In these approaches, the main control objective is still aggregate congestion, utility, service regularity, or a closely related temporal measure.

Fairness provides a related but different angle. Jain's index gives a scale independent measure of allocation equality \cite{jain1984}, while broader research on wireless fairness explores how such measures trade off against the system efficiency and channel variability \cite{shi2014survey}. Mathematically, proportional fairness often stems from log-utility maximization \cite{mo2000}, while generalized axiomatic treatments distinguish max–min from proportional regimes \cite{lan2010}. These metrics are usually applied to rates, utilities, or long-run service allocations. They do not, by themselves, create a per-slot control policy that acts on the relative geometry of the physical queue vector. A general potential also lets queue disparities be shaped to suit the application. Quadratic penalties emphasize variance, while robust alternatives inspired by Huber and Charbonnier functions can reduce sensitivity to unusually large pairwise differences \cite{huber1964,charbonnier1997}. 

Addressing this limitation is vital because two stable policies may have similar total backlog and cost while producing very different queue profiles. For instance, a channel-aware scheduler might consistently prioritize high rate users yet still push weak channel or delay-critical traffic toward its normalized queue capacity. Aggregate drift does not tell us whether such imbalance is shrinking, staying flat, or getting worse. Likewise, a time average fairness constraint may be met even when large queue disparities appear over meaningful time scales.

In a different line of work, the incremental stability and contraction theory viewpoints focus on trajectory divergence and state variation in dynamical systems \cite{lohmiller1998,angeli2002, raygurusmc}. Incremental stability ensures the trajectories/solutions of a dynamical system to forget their starting point and move towards each other. Motivated by this incremental viewpoint of the solutions of a differential/difference equation, we propose a new framework for analyzing network queues. By incorporating incremental Lyapunov stability and virtual system formulations, we solve the optimal power allocation problem in coupled wireless settings. As per the author's knowledge, this work represents the first application of incremental stability principles to characterize the long-term behavior of network queues. The main contributions are summarized below.
\begin{itemize}
\vspace{-1mm}
    \item A composite Lyapunov formulation, called \emph{IDPP}, is developed by combining the standard quadratic backlog energy with a incremental Lyapunov inspired weighted queue dispersion potential.

    \item The corresponding per slot optimal policy is derived and shown to minimize an upper bound on the composite drift plus penalty. The optimization structure remains the same as standard DPP, with only the queue-pressure coefficients modified.

    \item Strong queue stability, an $O(1/V)$ time-average penalty gap, and a long-run bound on the queue-shape measure are established under an aggregate slack condition and a directional shape authority condition.

    \item For networks with different types (slices) of users, the quadratic dispersion potential is decomposed exactly into intra-slice and inter-slice components. This avoids explicit enumeration of all user pairs while producing the same scheduling pressure.

    \item The framework is extended to smooth nonlinear disagreement potentials. Further, its connection to standard fairness measures, including Jain-type equality and Gini type disparity, is established.

    \vspace{-1mm}
\end{itemize}

The rest of the paper is organized as follows. Section II sets up the queueing model and reviews baseline DPP. Section III develops IDPP and its guarantees. Sections IV and V cover the inter-slice/intra-slice decomposition and relation to fairness indexes. Section VI shows the simulation results and the last section closes our discussion with a conclusion.

\section{System Model and DPP}
\label{sec:system_model}
We consider a shared wireless system in which multiple users or flows contend for limited radio resources and maintain traffic queues whose backlogs evolve over time. At each scheduling epoch, the controller selects a power allocation action that determines the instantaneous service rates through the underlying wireless channel model. Power allocation is a natural control mechanism in this setting because it directly affects link capacity, interference, and energy expenditure, while indirectly shaping the evolution of queue backlogs across the network.

Let us consider a network with $N$ queues indexed as
$\mathcal N=\{1,\ldots,N\}$. The queue dynamics is modelled as
\begin{equation}
    q_i(k+1)
    =
    \big[q_i(k)-\hat{\mu}_i(k)\big]^+
    +a_i(k),
    \label{eq:projected_queue}
\end{equation} where $q_i(k)$ denote the backlog for
$ith$ queue, $a_i(k)$ denote the exogenous
arrivals, $\hat{\mu}_i(k)$ is the offered
service and 
$[x]^+\triangleq\max\{x,0\}$. For the considered model, the actual departure at slot k is:
    $\mu_i(k)
    =
    \min\big\{q_i(k),\hat{\mu}_i(k)\big\}$.
Hence, \eqref{eq:projected_queue} can be written as
\vspace{-2mm}
\begin{equation}
    q_i(k+1)
    =
    q_i(k)+a_i(k)-\mu_i(k).
    \label{eq:effective_update}
\end{equation}
Each slot, the scheduler observes $\bm q(k)$ and $\bm H(k)$ and chooses the power vector $\bm P(k)$. The channel coefficient of user $i$ is modeled using Rayleigh fading:
\begin{equation}
    g_i(k)\sim\mathcal{CN}(0,\Omega_i),
    \qquad
    H_i(k)=|g_i(k)|^2,
    \label{eq:rayleigh_channel}
\end{equation}
where $H_i(k)$ is the
corresponding channel power gain. The offered service is considered to follow a bounded Shannon rate:
\vspace{-2mm}
\begin{equation}
    \hat{\mu}_i(k)
    =
    \min\left\{
        \mu_{i,\max},
        W_i\log_2\left(
            1+\frac{H_i(k)P_i(k)}{N_0W_i}
        \right)
    \right\},
    \label{eq:shannon_service}
\end{equation}
where $W_i$ is the bandwidth for user i, $N_0$ is the noise power
spectral density, and $\mu_{i,\max}$ is the maximum service supported
during one slot. The coupled set for power allocation is defined as:
\vspace{-2mm}
\begin{equation}
    \mathcal P
    =
    \left\{
        \bm P:
        0\le P_i\le P_{i,\max},\ \forall i,
        \quad
        \sum_{i=1}^N P_i\le P_{\mathrm{tot}}
    \right\},
    \label{eq:power_region}
\end{equation}
where $P_{i,\max}$ and $P_{\mathrm{tot}}$ denote the per-user and total
power budgets, respectively. Note that, the service rates are coupled
through the shared power constraint.

\subsection{Standard Drift-Plus-Penalty}
A Standard DPP employs the quadratic Lyapunov function
\vspace{-2mm}
\begin{equation}
    L\big(\bm q(k)\big)
    =
    \frac{1}{2}\sum_{i=1}^N q_i(k)^2.
    \label{eq:quadratic_lyapunov}
\end{equation}
Using the queue variation \eqref{eq:effective_update} and the
bounded second moment assumption \cite{neely2010}, the one-slot conditional drift can be derived to be
upper bounded by a constant $B_{dpp}$ (function of max. arrival and max. service bound) plus a term of the form
\begin{equation}
    \sum_{i=1}^N
    q_i(k)\,
    \mathbb E\!\left[
        a_i(k)-\mu_i(k)
        \mid \bm q(k)
    \right].
\end{equation}
In the considered network model, arrivals are exogenous and independent of the current
allocation decision. So, the DPP scheduler minimizes the drift
together with a weighted operating cost (power cost) expressed as:
\begin{equation}
    C\big(\bm P(k)\big)
    =
    \sum_{i=1}^N c_iP_i(k),
    \qquad c_i>0.
    \label{eq:power_cost}
\end{equation}
The scheduler optimizes the composite term:
\begin{equation}
\begin{aligned}
    \bm P_{\mathrm{DPP}}(k)
    \in
    \arg\max_{\bm P\in\mathcal P}
    \Bigg\{
        &\sum_{i=1}^N
        q_i(k)\mu_i\big(P_i,H_i(k),q_i(k)\big)\\
        &-
        V\sum_{i=1}^N c_iP_i
    \Bigg\},
\end{aligned}
\label{eq:baseline_dpp}
\end{equation}
where $V>0$ controls the tradeoff between queue backlog and power
consumption. 
The optimal solution \cite{neely2010} of
\eqref{eq:baseline_dpp} is 
\begin{equation}
    P_i^{\mathrm{DPP}}(k)
    =
    \left[
        \frac{q_i(k)W_i}
        {\ln(2)\big(Vc_i+\nu(k)\big)}
        -
        \frac{N_0W_i}{H_i(k)}
    \right]_{0}^{\bar P_i(k)},
    \label{eq:dpp_closed_form}
\end{equation}
where $[x]_0^{b}\triangleq\min\{b,\max\{0,x\}\}$ and
\begin{equation}
    \bar P_i(k)
    =
    \min\left\{
        P_{i,\max},
        \frac{N_0W_i}{H_i(k)}
        \left[
            2^{\frac{\min\{q_i(k),\mu_{i,\max}\}}{W_i}}-1
        \right]
    \right\}.
    \label{eq:effective_power_cap}
\end{equation}
The multiplier $\nu(k)\ge0$ is selected such that
\begin{equation}
    \sum_{i=1}^N P_i^{\mathrm{DPP}}(k)
    \le P_{\mathrm{tot}},
    \qquad
    \nu(k)
    \left(
        \sum_{i=1}^N P_i^{\mathrm{DPP}}(k)
        -P_{\mathrm{tot}}
    \right)=0.
    \label{eq:dpp_complementarity}
\end{equation}
The optimal service rate for an user i then can be computed using \eqref{eq:shannon_service}.

\section{Incremental Drift-Plus-Penalty}
\label{sec:soft_idpp}
From \eqref{eq:dpp_closed_form}, we can check that the standard DPP allocates more power to user queues with larger backlog (1st term) and stronger channel (2nd term). But it does not explicitly control how
the total backlog is distributed among the queues. This motivates us to formulate the queue dispersion aware formulation developed in this section. For the queue $i$, define
\begin{equation}
    z_i(k)=\frac{q_i(k)}{\theta_i},
    \qquad
    \boldsymbol{\Theta}
    =\operatorname{diag}(\theta_1,\ldots,\theta_N).
    \label{eq:idpp_normalized_queue}
\end{equation}
where $\theta_i>0$ is a normalized weight (it can be reference backlog or maximum queue backlog or queue scales or service priorities). Choosing $\theta_i=1$ for all $i$ recovers
unscaled queue differences, whereas a smaller $\theta_i$ assigns greater
relative significance to a given backlog at queue $i$. 
From the equation
\eqref{eq:effective_update},
\begin{equation}
z_i(k+1)
=
z_i(k)+\delta_i(k),
\qquad
\delta_i(k)
=
\frac{a_i(k)-\mu_i(k)}{\theta_i}.
\label{eq:normalized_virtual_queue}
\end{equation}
Thus, the normalized queue trajectories for all the users can be regarded as
solutions of the common virual or auxiliary system \cite{raygurusmc}
\begin{equation}
x(k+1)=x(k)+u_{\delta}(k),
\label{eq:idpp_virtual_system}
\end{equation}
where the trajectory corresponding to queue (i) is obtained by
setting $(x(k)=z_i(k))$ and $(u_{\delta}(k)=\delta_i(k))$. So, we can compare the convergence of different user queue trajectories to each other,
through an incremental Lyapunov function.\\

For each pair $(i,j\in\mathcal N)$, define a pairwise dispersion
\begin{equation}
e_{ij}(k)=z_i(k)-z_j(k)
\label{eq:pairwise_incremental_state}
\end{equation}
and a quadratic incremental Lyapunov function \cite{angeli2002}
\begin{equation}
V_{ij}(k)=\frac{1}{2}e_{ij}(k)^2.
\label{eq:pairwise_incremental_energy}
\end{equation}
Aggregating over all unordered queue pairs gives
\begin{equation}
W_{\rm q}(\bm z)
=
\frac{1}{2}\sum_{i<j}(z_i-z_j)^2.
\label{eq:quadratic_pairwise_dispersion}
\end{equation}
The function $(W_{\rm q})$ is nonnegative and vanishes if and only if
all normalized queues are equal. We incorporate $(W_{\rm q})$ into
the DPP Lyapunov function so that the scheduling decision responds not
only to individual queue backlogs but also to their relative
dispersion.
\subsection{Quadratic IDPP}
\label{subsec:quadratic_idpp}
The quadratic sIDPP composite Lyapunov function is
\begin{equation}
    L_{\eta}^{\rm q}(\bm q)
    =
    \frac{1}{2}\sum_{i=1}^{N}q_i^2
    +\eta W_{\rm q}(\boldsymbol{\Theta}^{-1}\bm q),
    \qquad \eta\ge0.
    \label{eq:quadratic_composite_lyapunov}
\end{equation}
Using

\begin{equation}
\begin{aligned}
&W_{\rm q}(\bm z(k+1))-W_{\rm q}(\bm z(k))\\
&=
\sum_{i<j}
\bigl(z_i(k)-z_j(k)\bigr)
\bigl(\delta_i(k)-\delta_j(k)\bigr)\\
&\quad+
\frac12\sum_{i<j}
\bigl(\delta_i(k)-\delta_j(k)\bigr)^2.
\end{aligned}
\label{eq:quadratic_dispersion_exact_increment}
\end{equation}
and the identity
\begin{equation}
    \sum_{i<j}(z_i-z_j)(\delta_i-\delta_j)
    =
    \sum_{i=1}^{N}
    \left[
        \sum_{j\ne i}(z_i-z_j)
    \right]\delta_i,
    \label{eq:pairwise_linear_identity}
\end{equation}
The one-slot variation of
\eqref{eq:quadratic_composite_lyapunov} is
\begin{equation}
\begin{aligned}
&L_{\eta}^{\rm q}\bigl(\bm q(k+1)\bigr)
-L_{\eta}^{\rm q}\bigl(\bm q(k)\bigr)\\
&\quad=
\sum_{i=1}^{N}
p_{\eta,i}^{\rm q}\bigl(\bm q(k)\bigr)\xi_i(k)\\
&\qquad+
R_{\eta}^{\rm q}\bigl(\bm\xi(k)\bigr).
\end{aligned}
\label{eq:quadratic_composite_exact_increment}
\end{equation}
where
\begin{equation}
\xi_i(k)
=
a_i(k)-\mu_i(k),
\end{equation}
\begin{equation}
p_{\eta,i}^{\rm q}\bigl(\bm q(k)\bigr)
=
q_i(k)
+
\frac{\eta}{\theta_i}
\sum_{\substack{j=1\\j\ne i}}^{N}
\bigl(z_i(k)-z_j(k)\bigr),
\label{eq:quadratic_idpp_pressure}
\end{equation}
and
\begin{equation}
\begin{aligned}
R_{\eta}^{\rm q}\bigl(\bm\xi(k)\bigr)
&=
\frac{1}{2}\sum_{i=1}^{N}\xi_i(k)^2\
+
\frac{\eta}{2}
\sum_{i<j}
\left(
\frac{\xi_i(k)}{\theta_i}
-
\frac{\xi_j(k)}{\theta_j}
\right)^2
\ge 0.
\end{aligned}
\label{eq:quadratic_idpp_remainder}
\end{equation}
The coefficient term $(p_{\eta,i}^{\rm q})$ consists of the standard DPP
pressure $(q_i(k))$ and a pairwise queue-dispersion correction. The
correction is positive when queue (i) is large relative to the other
normalized queues and negative when it is relatively small. Setting
$(\eta=0)$ gives $(p_{\eta,i}^{\rm q}=q_i)$, thereby recovering the
standard DPP pressure.

Let $\mathcal F_k$ denote the information available when the slot-$k$
power decision is made, including $\bm q(k)$ and $\bm H(k)$. Under the bounded
second-moment assumption
$
\mathbb E\left[
a_i(k)^2\mid\mathcal F_k
\right]
\le A_i^{(2)}
$
and $(0\le\mu_i(k)\le\mu_{i,\max})$, we have
\[
\mathbb E\left[
\xi_i(k)^2\mid\mathcal F_k
\right]
\le
A_i^{(2)}+\mu_{i,\max}^2.
\]
Expanding
\[
\sum_{i<j}(y_i-y_j)^2
=
N\sum_{i=1}^{N}y_i^2
-
\left(\sum_{i=1}^{N}y_i\right)^2
\le
N\sum_{i=1}^{N}y_i^2.
\]
and using it with
$(y_i=\xi_i(k)/\theta_i)$, we can get
\begin{equation}
\mathbb E\left[
R_{\eta}^{\rm q}\bigl(\bm\xi(k)\bigr)
\mid\mathcal F_k
\right]
\le B_{\eta}^{\rm q},
\label{eq:quadratic_remainder_bound}
\end{equation}
where
\begin{equation}
B_{\eta}^{\rm q}
=
\frac{1}{2}
\sum_{i=1}^{N}
\left(
1+\frac{\eta N}{\theta_i^2}
\right)
\left(
A_i^{(2)}+\mu_{i,\max}^2
\right).
\label{eq:quadratic_drift_constant}
\end{equation}

Adding the same weighted power penalty $(VC(\bm P(k)))$ used in
standard DPP, yields
\begin{equation}
\begin{aligned}
&\mathbb E\Big[
L_{\eta}^{\rm q}\bigl(\bm q(k+1)\bigr)
-L_{\eta}^{\rm q}\bigl(\bm q(k)\bigr)
+VC\bigl(\bm P(k)\bigr)
,\bigm|,
\mathcal F_k
\Big]\\
&\quad\le
B_{\eta}^{\rm q}
+
\sum_{i=1}^{N}
p_{\eta,i}^{\rm q}\bigl(\bm q(k)\bigr)
\mathbb E\left[
a_i(k)\mid\mathcal F_k
\right]\\
&\qquad-
\mathbb E\Bigg[
\sum_{i=1}^{N}
p_{\eta,i}^{\rm q}\bigl(\bm q(k)\bigr)\mu_i(k)
-
VC\bigl(\bm P(k)\bigr)
,\biggm|,
\mathcal F_k
\Bigg].
\end{aligned}
\label{eq:quadratic_idpp_dpp_bound}
\end{equation}
Arrivals are exogenous and independent of the current
power allocation decision, so the first two terms on the RHS
of \eqref{eq:quadratic_idpp_dpp_bound} are independent of
$(\bm P(k))$. 
Define the largest useful service and power limit for queue (i) in slot (k) as
\begin{equation}
\bar\mu_i(k)=\min\{q_i(k),\mu_{i,\max}\}
\label{eq:idpp_useful_service}
\end{equation}
\begin{equation}
\bar P_i(k)
=
\min\left\{
P_{i,\max},
\frac{N_0W_i}{H_i(k)}
\left(
2^{\bar\mu_i(k)/W_i}-1
\right)
\right\}.
\label{eq:idpp_useful_power}
\end{equation}
For
$(0\le P_i\le\bar P_i(k))$, define
\begin{equation}
r_i(k,P_i)
=
W_i\log_2\left(
1+\frac{H_i(k)P_i}{N_0W_i}
\right).
\label{eq:idpp_rate_on_useful_interval}
\end{equation}
So, by construction of $\bar P_i(k)$, and \eqref{eq:shannon_service}, $r_i(k,P_i)=\mu_i(P_i,H_i(k),q_i(k))$ on this interval.
Given the observed queue state and channel state, the quadratic soft-IDPP power-allocation problem is
\begin{equation}
\begin{aligned}
\underset{\bm P}{\operatorname{maximize}}
\quad&
\sum_{i=1}^{N}
\left[
p_{\eta,i}^{\rm q}\bigl(\bm q(k)\bigr)
\right]^+
r_i(k,P_i)
-
V\sum_{i=1}^{N}c_iP_i
\\
\operatorname{subject\ to}
&
\sum_{i=1}^{N}P_i
\le P_{\rm tot},
\quad
0\le P_i\le\bar P_i(k),
\ i\in\mathcal N.
\end{aligned}
\label{eq:quadratic_idpp_problem}
\end{equation}
If
$p_{\eta,i}^{\rm q}(\bm q(k))<0$, then a positive service to queue $i$
decreases the objective while positive power incurs a cost. Because
idling is feasible and the shared constraint is an upper bound,
setting $P_i=0$ cannot reduce the objective.\\

Since $H_i(k)>0$ for the Rayleigh-fading model generally,
the optimization problem is solved for $H_i(k)>0$. For
completeness, we set $\bar P_i(k)=0$ whenever $H_i(k)=0$.

\begin{proposition}
\label{prop:quadratic_idpp_solution}
For the IDPP problem in
\eqref{eq:quadratic_idpp_problem}, the optimal allocation is
\begin{equation}
    P_i^{\rm QIDPP}(k)
    =
    \left[
        \frac{
            \bigl[
                p_{\eta,i}^{\rm q}\bigl(\bm q(k)\bigr)
            \bigr]^+ W_i
        }{
            \ln(2)\bigl(Vc_i+\nu_\eta(k)\bigr)
        }
        -
        \frac{N_0W_i}{H_i(k)}
    \right]_{0}^{\bar P_i(k)},
\label{eq:quadratic_idpp_closed_form}
\end{equation}
for $H_i(k)>0$, where$
    [x]_{0}^{b}
    \triangleq
    \min\{b,\max\{0,x\}\}.$
The multiplier
$\nu_\eta(k)\ge0$ satisfies
\begin{equation}
\begin{aligned}
    &\sum_{i=1}^{N}P_i^{\rm QIDPP}(k)
    \le P_{\rm tot},\\
    &\nu_\eta(k)
    \left(
        \sum_{i=1}^{N}P_i^{\rm QIDPP}(k)
        -P_{\rm tot}
    \right)
    =0.
\end{aligned}
\label{eq:quadratic_idpp_complementarity}
\end{equation}
\end{proposition}

\begin{IEEEproof}
Define
\begin{equation}
    w_i(k)
    =
    \bigl[
        p_{\eta,i}^{\rm q}\bigl(\bm q(k)\bigr)
    \bigr]^+.
\end{equation}
At slot $k$, the Hessian of the objective in
\eqref{eq:quadratic_idpp_problem} with respect to $\bm P$ is diagonal
and negative semidefinite. Hence, the objective is concave in
$\bm P$. Since the total power and individual power constraints are
affine, the feasible set is convex. Hence, the KKT conditions are sufficient for
optimality.

Let $\nu_\eta(k)\ge0$ be the multiplier associated with the
sum-power constraint. For a given $\nu_\eta(k)$, the allocation for
user $i$ is obtained from
\begin{equation}
    \underset{0\le P_i\le\bar P_i(k)}
    {\operatorname{maximize}}
    \quad
    w_i(k)r_i(k,P_i)
    -
    \bigl(Vc_i+\nu_\eta(k)\bigr)P_i.
\label{eq:idpp_scalar_problem}
\end{equation}
For $H_i(k)>0$, the derivative of the objective in
\eqref{eq:idpp_scalar_problem} with respect to $P_i$ is
\begin{equation}
    \frac{
        w_i(k)W_iH_i(k)
    }{
        \ln(2)\bigl(N_0W_i+H_i(k)P_i\bigr)
    }
    -Vc_i-\nu_\eta(k).
\label{eq:idpp_kkt_stationarity}
\end{equation}
The unconstrained stationary point is
\begin{equation}
    P_i
    =
    \frac{
        w_i(k)W_i
    }{
        \ln(2)\bigl(Vc_i+\nu_\eta(k)\bigr)
    }
    -
    \frac{N_0W_i}{H_i(k)}.
\end{equation}
Projecting this point onto the interval
$0\le P_i\le\bar P_i(k)$ gives
\eqref{eq:quadratic_idpp_closed_form}. The multiplier
$\nu_\eta(k)$ is selected to satisfy
\eqref{eq:quadratic_idpp_complementarity}. If $w_i(k)=0$, the objective contribution of user $i$ is
$-Vc_iP_i$, and its optimal allocation is zero. 
\end{IEEEproof}

\subsection{General Pairwise IDPP}
\label{subsec:general_pairwise_idpp}
We can generalize the quadratic IDPP with a differentiable
pairwise function $\phi_{ij}(.)$. For every unordered pair $\{i,j\}$, let
$\phi_{ij}:\mathbb R\rightarrow\mathbb R_+$ be  a Lipschitz continuously
differentiable and satisfy
\begin{equation}
\begin{aligned}
    &\phi_{ij}(s)=\phi_{ji}(s),\\
    &\phi_{ij}(-s)=\phi_{ij}(s),\\
    &\phi_{ij}(0)=0,
    \qquad
    \phi_{ij}(s)>0\ \text{for }s\ne0.
\end{aligned}
\label{eq:pairwise_potential_properties}
\end{equation}
Define
\begin{equation}
    \Phi(\bm z)
    =
    \frac{1}{2}
    \sum_{i=1}^{N}
    \sum_{\substack{j=1\\j\ne i}}^{N}
    \phi_{ij}(z_i-z_j).
    \label{eq:general_pairwise_potential}
\end{equation}
As
$\phi_{ij}$ is even, $\phi_{ij}'$ is odd, then:
\begin{equation}
    \frac{\partial\Phi(\bm z)}{\partial z_i}
    =
    \sum_{j\ne i}\phi_{ij}'(z_i-z_j).
    \label{eq:general_pairwise_gradient}
\end{equation}

The general composite Lyapunov function is
\begin{equation}
    L_\eta(\bm q)
    =
    \frac{1}{2}\|\bm q\|^2
    +\eta\Phi(\boldsymbol{\Theta}^{-1}\bm q),
    \label{eq:general_idpp_lyapunov}
\end{equation}
and its drift coefficient is
\begin{equation}
\begin{aligned}
    p_{\eta,i}(\bm q)
    &=
    \frac{\partial L_\eta(\bm q)}{\partial q_i}
    =
    q_i+\frac{\eta}{\theta_i}
    \sum_{j\ne i}\phi_{ij}'(z_i-z_j).
\end{aligned}
\label{eq:general_pairwise_pressure}
\end{equation}
The general IDPP policy is
\begin{equation}
\begin{aligned}
    \bm P_{\rm IDPP}(k)
    \in
    \mathop{\operatorname{arg\,max}}_{\bm P\in\mathcal P}
    \Bigg\{
        &\sum_{i=1}^{N}
        [p_{\eta,i}(\bm q(k))]^+
        \mu_i\bigl(P_i,H_i(k),q_i(k)\bigr)\\
        &-V\sum_{i=1}^{N}c_iP_i
    \Bigg\}.
\end{aligned}
\label{eq:general_pairwise_idpp_policy}
\end{equation}
As in the quadratic case, an optimizer never exceeds the useful power
limit \eqref{eq:idpp_useful_power}. Therefore, for $H_i(k)>0$,
\begin{equation}
    P_i^{\rm IDPP}(k)
    =
    \left[
        \frac{
            [p_{\eta,i}(\bm q(k))]^+W_i
        }{
            \ln(2)\bigl(Vc_i+\nu_\eta(k)\bigr)
        }
        -
        \frac{N_0W_i}{H_i(k)}
    \right]_{0}^{\bar P_i(k)},
    \label{eq:general_idpp_closed_form}
\end{equation}
with $\nu_\eta(k)$ selected by the total-power complementary-slackness
conditions in \eqref{eq:quadratic_idpp_complementarity}.

\subsection{IDPP Bound}
\label{subsec:idpp_drift}
Assume that the gradient of $\Phi$ is $L_\Phi$-Lipschitz. Then, by the smoothness inequality,
\begin{equation}
\begin{split}
\Phi\bigl(\bm z(k+1)\bigr)-\Phi\bigl(\bm z(k)\bigr)
\le
\nabla\Phi\bigl(\bm z(k)\bigr)^\top \boldsymbol{\Theta}^{-1}\bm\xi(k)\\
+\frac{L_\Phi}{2}\bigl\|\boldsymbol{\Theta}^{-1}\bm\xi(k)\bigr\|^2,
\label{eq:idpp_pairwise_increment_bound}
\end{split}
\end{equation}
where $\bm z(k+1)-\bm z(k)=\boldsymbol{\Theta}^{-1}\bm\xi(k)$. Combining \eqref{eq:idpp_pairwise_increment_bound} with the quadratic backlog variation yields
\begin{equation}
\begin{split}
L_\eta\bigl(\bm q(k+1)\bigr)-L_\eta\bigl(\bm q(k)\bigr)
\le
\bm p_\eta\bigl(\bm q(k)\bigr)^\top\bm\xi(k)\\
+\frac{1}{2}\|\bm\xi(k)\|^2
+\frac{\eta L_\Phi}{2}\bigl\|\boldsymbol{\Theta}^{-1}\bm\xi(k)\bigr\|^2.
\label{eq:idpp_sample_path_drift}
\end{split}
\end{equation}
Define the second order smooth remainder as:
\begin{equation}
R_\eta(\bm\xi)
\triangleq
\frac{1}{2}\|\bm\xi\|^2
+
\frac{\eta L_\Phi}{2}
\|\boldsymbol{\Theta}^{-1}\bm\xi\|^2.
\label{eq:general_idpp_remainder}
\end{equation}
Let
\begin{equation}
B_\xi
\triangleq
\sum_{i=1}^{N}
\left(A_i^{(2)}+\mu_{i,\max}^2\right).
\label{eq:B_xi_definition}
\end{equation}
Then exploting bounded second moment assumption,
\begin{equation}
\mathbb E\!\left[
R_\eta(\bm\xi(k))
\mid\mathcal F_k
\right]
\le B_\eta,
\label{eq:general_remainder_bound}
\end{equation}
where
\begin{equation}
B_\eta
\triangleq
\frac{B_\xi}{2}
\left(
1+\eta L_\Phi
\|\boldsymbol{\Theta}^{-1}\|_2^2
\right).
\label{eq:general_drift_constant}
\end{equation}
Taking conditional expectation with respect to $\mathcal F_k$ and adding the penalty term gives
\begin{equation}
\begin{aligned}
&\mathbb E\Big[
L_\eta\bigl(\bm q(k+1)\bigr)-L_\eta\bigl(\bm q(k)\bigr)
+VC\bigl(\bm P(k)\bigr)
\mid \mathcal F_k
\Big]\\
&\quad\le
\mathbb E\Big[
R_{\eta}^{}\bigl(\bm\xi(k)\bigr)
\mid \mathcal F_k
\Big]
+\bm p_\eta\bigl(\bm q(k)\bigr)^\top
\mathbb E\bigl[\bm a(k)-\boldsymbol{\mu}(k)\mid\mathcal F_k\bigr]\\
&\qquad+
V\mathbb E\bigl[C\bigl(\bm P(k)\bigr)\mid\mathcal F_k\bigr].
\end{aligned}
\label{eq:idpp_drift_plus_penalty_bound_pre}
\end{equation}
Therefore,
\begin{equation}
\begin{aligned}
&\mathbb E\Big[
L_\eta\bigl(\bm q(k+1)\bigr)-L_\eta\bigl(\bm q(k)\bigr)
+VC\bigl(\bm P(k)\bigr)
\mid \mathcal F_k
\Big]\\
&\quad\le
B_{\eta}^{}
+\bm p_\eta\bigl(\bm q(k)\bigr)^\top
\mathbb E\bigl[\bm a(k)-\boldsymbol{\mu}(k)\mid\mathcal F_k\bigr]\\
&\qquad+
V\mathbb E\bigl[C\bigl(\bm P(k)\bigr)\mid\mathcal F_k\bigr].
\end{aligned}
\label{eq:idpp_drift_plus_penalty_bound}
\end{equation}

Using $\bm\xi(k)=\bm a(k)-\boldsymbol{\mu}(k)$, the right-hand side of \eqref{eq:idpp_drift_plus_penalty_bound} can be written as
\begin{equation}
\begin{aligned}
B_{\eta}^{}
&+
\bm p_\eta\bigl(\bm q(k)\bigr)^\top
\mathbb E\!\left[
\bm a(k)\mid\mathcal F_k
\right]\\
&+
\mathbb E\!\left[
-\bm p_\eta\bigl(\bm q(k)\bigr)^\top\boldsymbol{\mu}(k)
+VC\bigl(\bm P(k)\bigr)
\mid\mathcal F_k
\right].
\end{aligned}
\end{equation}
The first term is constant, and the second term is independent of the current power decision because the arrivals are exogenous. Therefore, minimizing the drift-plus-penalty upper bound is equivalent to minimizing
\begin{equation}
-\bm p_\eta\bigl(\bm q(k)\bigr)^\top\boldsymbol{\mu}(k)
+VC\bigl(\bm P(k)\bigr),
\end{equation}
or, equivalently, maximizing
\begin{equation}
\bm p_\eta\bigl(\bm q(k)\bigr)^\top\boldsymbol{\mu}(k)
-VC\bigl(\bm P(k)\bigr).
\end{equation}
Since idle power is considered feasible, any queue with negative pressure is assigned zero power. Hence, replacing $p_{\eta,i}$ with $[p_{\eta,i}]^+$ yields \eqref{eq:general_pairwise_idpp_policy}. The result can be summarized in the form of a lemma as:

\begin{lemma}
\label{lem:idpp_drift_bound}
Given the network model \eqref{eq:effective_update} and stated assumptions, the conditional one slot IDPP associated with the composite Lyapunov function  \eqref{eq:general_idpp_lyapunov} satisfies the bound given in \eqref{eq:idpp_drift_plus_penalty_bound}. The IDPP policy in \eqref{eq:general_pairwise_idpp_policy} minimizes the corresponding IDPP upper bound.
\end{lemma}
\subsection{Queue Stability}
\label{subsec:idpp_stability}

Minimizing the one-slot drift-plus-penalty bound determines the IDPP scheduling rule, but does not by itself guarantee queue stability or bounded queue dispersion.
Define the conditional Lyapunov drift as
\begin{equation}
\begin{aligned}
\Delta_\eta(\bm q)
\triangleq
\mathbb E\big[&L_\eta(\bm q(k+1))
-L_\eta(\bm q(k))\mid
\bm q(k)=\bm q\big].
\end{aligned}
\label{eq:idpp_conditional_drift}
\end{equation}

Let $\pi^{\rm c}$ be a feasible comparison policy. Define its conditional expected service surplus as
\begin{equation}
\bm s^{\rm c}(\bm q)
\triangleq
\mathbb E\left[
\boldsymbol{\mu}^{\rm c}(k)-\bm a(k)
\mid \bm q(k)=\bm q
\right].
\label{eq:corrective_service_surplus}
\end{equation}
Let $\Psi_\Phi:\mathbb R^N\to\mathbb R_+$ denote a continuous queue-dispersion measure satisfying
$\Psi_\Phi(\bm z)=0$ if and only if $z_1=\cdots=z_N$. We need the following assumption for proving the queue stability.
\begin{assumption}
\label{ass:idpp_corrective_authority}
There exist a feasible comparison rule $\pi^{\rm c}$ and constants
$\epsilon_q>0$, $b_q\ge0$, $\gamma_\Phi\ge0$, and $b_\Phi\ge0$ such
that, for every $\bm q\in\mathbb R_+^N$,
\begin{equation}
\bm q^\top\bm s^{\rm c}(\bm q)
\ge
\epsilon_q\|\bm q\|_1-b_q,
\label{eq:idpp_aggregate_slack}
\end{equation}
\begin{equation}
\begin{aligned}
&\big[\boldsymbol{\Theta}^{-1}
\nabla\Phi(\bm z)\big]^\top
\bm s^{\rm c}(\bm q)
\ge
\gamma_\Phi\Psi_\Phi(\bm z)-b_\Phi.
\end{aligned}
\label{eq:idpp_pairwise_authority}
\end{equation}
\end{assumption}

where $\bm z=\boldsymbol{\Theta}^{-1}\bm q$. Equation \eqref{eq:idpp_aggregate_slack} is the standard aggregate service slack condition used in conventional DPP. Equation \eqref{eq:idpp_pairwise_authority} is an additional dispersion- slack condition requiring the service surplus to reduce queue dispersion at a rate proportional to $\Psi_\Phi(\bm z)$, up to the constant $b_\Phi$. The assumption is satisfied when the service
has sufficient directional slack along both the backlog
and queue dispersion directions.

For quadratic soft-IDPP, define
\begin{equation}
\begin{aligned}
\Psi_{\rm q}(\bm z)
&=\left[\sum_{i<j}(z_i-z_j)^2\right]^{1/2}
=\sqrt{2W_{\rm q}(\bm z)}.
\end{aligned}
\label{eq:quadratic_shape_measure}
\end{equation}
The quadratic potential satisfies
\begin{equation}
\|\nabla W_{\rm q}(\bm z)\|
=\sqrt{N}\,\Psi_{\rm q}(\bm z).
\label{eq:quadratic_gradient_dispersion_relation}
\end{equation}
Thus, $\Psi_{\rm q}$ has the same linear growth as $\nabla W_{\rm q}$, unlike the quadratic energy $W_{\rm q}$, which generally cannot be globally dominated by bounded service.

Using \eqref{eq:general_pairwise_pressure}, conditions
\eqref{eq:idpp_aggregate_slack} and
\eqref{eq:idpp_pairwise_authority} imply
\begin{equation}
\begin{aligned}
\bm p_\eta(\bm q)^\top\bm s^{\rm c}(\bm q)
&\ge \epsilon_q\|\bm q\|_1
+\eta\gamma_\Phi\Psi_\Phi(\bm z)
-b_\eta^{\rm c},
\end{aligned}
\label{eq:idpp_composite_slack}
\end{equation}
where $
b_\eta^{\rm c}=b_q+\eta b_\Phi.$
For the linear power cost in \eqref{eq:power_cost},
\begin{equation}
0\le C(\bm P(k))\le C_{\max},
\
C_{\max}=\max_{i\in\mathcal N}c_iP_{\rm tot}.
\label{eq:idpp_cost_bound}
\end{equation}
The queue stability is summarized in the following theorem.

\begin{theorem}
\label{thm:idpp_stability}
Suppose the one slot bound
\eqref{eq:idpp_drift_plus_penalty_bound} holds true, the assumption
\ref{ass:idpp_corrective_authority} is satisfied, and
$\mathbb E[L_\eta(\bm q(0))]<\infty$. Then, under the IDPP policy,
\begin{equation}
\limsup_{T\to\infty}
\frac{1}{T}\sum_{k=0}^{T-1}
\mathbb E[\|\bm q(k)\|_1]
\le
\frac{
B_\eta+VC_{\max}+b_\eta^{\rm c}
}{
\epsilon_q
}.
\label{eq:idpp_strong_stability}
\end{equation}
Furthermore, if $\eta>0$ and $\gamma_\Phi>0$, then
\begin{equation}
\limsup_{T\to\infty}
\frac{1}{T}\sum_{k=0}^{T-1}
\mathbb E[\Psi_\Phi(\bm z(k))]
\le
\frac{
B_\eta+VC_{\max}+b_\eta^{\rm c}
}{
\eta\gamma_\Phi
}.
\label{eq:idpp_pairwise_bound}
\end{equation}
\end{theorem}
\begin{IEEEproof}
Because the IDPP policy minimizes the action-dependent part of the one slot drift plus penalty bound, its value can not be greater than that policy which is obtained under any feasible comparison policy $\pi^{\rm c}$. Therefore,
\begin{equation}
\begin{aligned}
&\Delta_\eta(\bm q(k))
+V\mathbb E\big[
C_{\rm IDPP}(k)\mid\bm q(k)
\big]\\
& \le
B_\eta^{}
-\bm p_\eta(\bm q(k))^\top
\bm s^{\rm c}(\bm q(k))\
+
V\mathbb E\big[
C^{\rm c}(k)\mid\bm q(k)
\big].
\end{aligned}
\label{eq:idpp_comparison_drift}
\end{equation}
Using $C^{\rm c}(k)\le C_{\max}$ and
\eqref{eq:idpp_composite_slack} gives
\begin{equation}
\begin{aligned}
&\Delta_\eta(\bm q(k))
+V\mathbb E\big[
C_{\rm IDPP}(k)\mid\bm q(k)
\big]
\le \\
& B_\eta^{}+VC_{\max}+b_\eta^{\rm c}
-\epsilon_q||\bm q(k)||_1\
-
\eta\gamma\Phi\Psi_\Phi(\bm z(k)).
\end{aligned}
\label{eq123}
\end{equation}
Summing \eqref{eq123} over
$k=0,\ldots,T-1$, taking expectations, and canceling the intermediate Lyapunov terms yields
\begin{equation}
\begin{aligned}
&\mathbb E[L_\eta(\bm q(T))]
-\mathbb E[L_\eta(\bm q(0))]+V\sum_{k=0}^{T-1}
\mathbb E[C_{\rm IDPP}(k)]\\
&\quad+\epsilon_q\sum_{k=0}^{T-1}
\mathbb E[\|\bm q(k)\|_1]+\eta\gamma_\Phi\sum_{k=0}^{T-1}
\mathbb E[\Psi_\Phi(\bm z(k))]\\
&\le T\big(B_\eta^{}+VC_{\max}
+b_\eta^{\rm c}\big).
\end{aligned}
\label{eq:idpp_telescoping_bound}
\end{equation}
where we have used $\mathbb E[L_\eta(\bm q(0))] \rightarrow 0$, when $T \rightarrow \infty$. Dividing by
$T\epsilon_q$ and letting $T\to\infty$ proves
\eqref{eq:idpp_strong_stability}. If $\eta>0$ and
$\gamma_\Phi>0$, dividing instead by $T\eta\gamma_\Phi$ proves
\eqref{eq:idpp_pairwise_bound}.
\end{IEEEproof}

For quadratic IDPP case, $\Phi=W_{\rm q}$, 
$\Psi_\Phi=\Psi_{\rm q}$. Then
\eqref{eq:idpp_pairwise_bound} becomes
\begin{equation}
\begin{aligned}
&\limsup_{T\to\infty}\frac{1}{T}
\sum_{k=0}^{T-1}
\mathbb E[\Psi_{\rm q}(\bm z(k))]\le
\frac{B_\eta^{\rm q}+VC_{\max}+b_\eta^{\rm c}}
{\eta\gamma_{\rm q}}.
\end{aligned}
\label{eq:quadratic_pairwise_performance}
\end{equation}
where $\gamma_{\rm q}$ is the authority
constant. By \eqref{eq:quadratic_shape_measure}, this result bounds the long-term average expected separation among the normalized queues.

\subsubsection{IDPP Power Cost Performance}
\label{subsubsec:idpp_cost}
Let's consider $\Pi_{\rm ca}$ as the set of feasible
policies satisfying Assumption~\ref{ass:idpp_corrective_authority}.
Let $\pi_{\rm ca}^\star\in\Pi_{\rm ca}$ be a minimum cost
policy in this set, with corresponding constants
$b_q^\star$ and $b_\Phi^\star$, and suppose that
\begin{equation}
\mathbb E\!\left[
C^{\pi_{\rm ca}^\star}(k)
\mid \bm q(k)=\bm q
\right]
\le C_{\rm ca}^\star,
\qquad
\forall \bm q\in\mathbb R_+^N.
\label{eq:corrective_policy_cost_bound}
\end{equation}
Using $\Pi_{\rm ca}$ in the comparison inequality,
summing over time, and dropping the nonnegative backlog and dispersion
terms gives
\begin{equation}
\limsup_{T\to\infty}
\frac{1}{T}\sum_{k=0}^{T-1}
\mathbb E[C_{\rm IDPP}(k)]
\le
C_{ca}^\star+
\frac{B_\eta+b_q^\star+\eta b_\Phi^\star}{V}.
\label{eq:idpp_power_cost_gap}
\end{equation}
So, IDPP retains the conventional $O(1/V)$ cost gap relative to the optimal comparison policy satisfying the assumption 1. The constant $V$ controls the power backlog tradeoff, whereas increasing $\eta$ strengthens the
response to queue dispersion while increasing the finite constant in
\eqref{eq:idpp_power_cost_gap}.

\vspace{3mm}
\section{Inter-Slice and Intra-Slice Quadratic Formulation}
\label{sec:inter_intra_quadratic}
Although the preceding formulation applies to a generic multi queue wireless network, many practical deployments organize queues into service groups (slices) that share an aggregate power budget while serving different traffic classes or users. In this setting, power allocation has both an inter-slice component, which determines how resources are distributed across slices, and an intra-slice component, which determines how each slice serves its constituent queues.
The quadratic IDPP potential in
\eqref{eq:quadratic_pairwise_dispersion} measures the dispersion of the
normalized queue vector
$\bm z=\boldsymbol{\Theta}^{-1}\bm q$ through pairwise queue
differences. For a multi-group network, the same potential can be expressed
in terms of variations within each slice and variations among the
slice means.

Let $\mathcal S_1,\ldots,\mathcal S_S$ be a partition of
$\mathcal N=\{1,\ldots,N\}$, where $n_s=|\mathcal S_s|$. Define the
mean normalized backlog of slice $s$ and the mean normalized backlog
of the network as
\begin{equation}
    \bar z_s
    =
    \frac{1}{n_s}\sum_{i\in\mathcal S_s}z_i,
    \
    \bar z
    =
    \frac{1}{N}\sum_{s=1}^{S}n_s\bar z_s.
    \label{eq:z_means}
\end{equation}
The equivalent form can be expressed in terms of a lemma.
\begin{lemma}
\label{lem:inter_intra_decomposition}
For every $\bm z\in\mathbb R^N$,
\begin{equation}
\begin{aligned}
W_{\rm q}(\bm z)
=
\frac{N}{2}\Bigg[&
\sum_{s=1}^{S}\sum_{i\in\mathcal S_s}
(z_i-\bar z_s)^2 
+
\sum_{s=1}^{S}n_s(\bar z_s-\bar z)^2
\Bigg].
\end{aligned}
\label{eq:wq_inter_intra}
\end{equation}
\end{lemma}

\begin{IEEEproof}
Expanding,
\begin{equation}\label{eq234}
\begin{aligned}
& \sum_{i<j}(z_i-z_j)^2
=
\frac{1}{2}
\sum_{i=1}^{N}\sum_{j=1}^{N}(z_i-z_j)^2 \\
&=
N\sum_{i=1}^{N}z_i^2
-
\left(\sum_{i=1}^{N}z_i\right)^2 
=
N\sum_{i=1}^{N}(z_i-\bar z)^2.
\end{aligned}
\end{equation}
 For
$i\in\mathcal S_s$, write $
    z_i-\bar z
    =
    (z_i-\bar z_s)+(\bar z_s-\bar z).$
Squaring and summing over $i\in\mathcal S_s$ gives
\begin{equation}
\begin{aligned}
\sum_{i\in\mathcal S_s}(z_i-\bar z)^2
={}&
\sum_{i\in\mathcal S_s}(z_i-\bar z_s)^2 +
 n_s(\bar z_s-\bar z)^2,
\end{aligned}
\end{equation}
where the cross term vanishes because
\begin{equation}
    \sum_{i\in\mathcal S_s}(z_i-\bar z_s)=0.
\end{equation}
Summing over all slices we get
\begin{equation}
\begin{aligned}
\sum_{i=1}^{N}(z_i-\bar z)^2
={}&
\sum_{s=1}^{S}\sum_{i\in\mathcal S_s}
(z_i-\bar z_s)^2 +
\sum_{s=1}^{S}n_s(\bar z_s-\bar z)^2.
\end{aligned}
\label{eq:anova_z}
\end{equation}
 Combining
\eqref{eq234} and \eqref{eq:anova_z} yields
\eqref{eq:wq_inter_intra}.
\end{IEEEproof}

Equation \eqref{eq:wq_inter_intra} separates the quadratic potential
into an intra-slice component determined by $z_i-\bar z_s$ and an
inter-slice component determined by $\bar z_s-\bar z$. For
$i\in\mathcal S_s$, differentiating \eqref{eq:wq_inter_intra} gives
\begin{equation}
    \frac{\partial W_{\rm q}(\bm z)}{\partial z_i}
    =
    N(z_i-\bar z_s)+N(\bar z_s-\bar z).
    \label{eq:inter_intra_gradient}
\end{equation}
The corresponding quadratic IDPP pressure can therefore be written as
\begin{equation}
\begin{aligned}
p_{\eta,i}^{\rm SI}(\bm q)
={}&
q_i+
\frac{\eta N}{\theta_i}
\left[
(z_i-\bar z_s)+(\bar z_s-\bar z)
\right],
\quad i\in\mathcal S_s.
\end{aligned}
\label{eq:inter_intra_pressure}
\end{equation}
The first term inside the brackets represents the variation of queue
$i$ from the mean of its slice. The second represents the variation of
the slice mean from the mean of the network.

Furthermore,
\begin{equation}
\begin{aligned}
N\left[
(z_i-\bar z_s)+(\bar z_s-\bar z)
\right]
&=N(z_i-\bar z) =\sum_{j\ne i}(z_i-z_j).
\end{aligned}
\label{eq:inter_intra_pressure_identity}
\end{equation}
It follows that
\begin{equation}
    p_{\eta,i}^{\rm SI}(\bm q)
    =
    p_{\eta,i}^{\rm q}(\bm q),
    \label{eq:idpp_pressure_equivalence}
\end{equation}
where $p_{\eta,i}^{\rm q}$ is the quadratic IDPP pressure defined in
\eqref{eq:quadratic_idpp_pressure}.

Using \eqref{eq:inter_intra_pressure}, the quadratic IDPP power
allocation can equivalently be written as
\begin{equation}
\begin{aligned}
P_i^{\rm QIDPP}(k)
=
\Bigg[&
\frac{
    \big[p_{\eta,i}^{\rm SI}(\bm q(k))\big]^+W_i
}{
    \ln(2)\bigl(Vc_i+\nu_\eta(k)\bigr)
}
-
\frac{N_0W_i}{H_i(k)}
\Bigg]_{0}^{\bar P_i(k)}.
\end{aligned}
\label{eq:inter_intra_idpp_policy}
\end{equation}
Here, $\nu_\eta(k)$ is selected according to
\eqref{eq:quadratic_idpp_complementarity}. By
\eqref{eq:idpp_pressure_equivalence}, the allocation in
\eqref{eq:inter_intra_idpp_policy} is identical to the quadratic IDPP
allocation in \eqref{eq:quadratic_idpp_closed_form}. Thus, the same
policy can be represented directly through the intra-slice and
inter-slice queue variations.

This IDPP form avoids explicit evaluation of
all $N(N-1)/2$ queue pairs. Once the slice and global means
are computed, all pressures can be evaluated in
$O(N+S)$ operations rather than
$O(N^2)$ pairwise implementation.

\vspace{4mm}
\section{Relation to Jain Fairness Measure}
\label{sec:fairness_comparison}

IDPP uses queue dispersion as part of the scheduling pressure, and can be
related to standard fairness measures through the normalized queue
vector $\bm z=\boldsymbol{\Theta}^{-1}\bm q$.

For $\bm z\ge \bm 0$ and $\sum_{i=1}^{N}z_i>0$, Jain's index applied to
the normalized queue vector is
\begin{equation}
J(\bm z)
=
\frac{
    \left(\sum_{i=1}^{N}z_i\right)^2
}{
    N\sum_{i=1}^{N}z_i^2
}.
\label{eq:idpp_jain_index}
\end{equation}
Using the quadratic potential in
\eqref{eq:quadratic_pairwise_dispersion},
\begin{equation}
2W_{\rm q}(\bm z)
=
N\sum_{i=1}^{N}z_i^2
-
\left(\sum_{i=1}^{N}z_i\right)^2.
\label{eq:wq_jain_identity}
\end{equation}
Hence,
\begin{equation}
J(\bm z)
=
\frac{
    \left(\sum_{i=1}^{N}z_i\right)^2
}{
    \left(\sum_{i=1}^{N}z_i\right)^2
    +2W_{\rm q}(\bm z)
}.
\label{eq:jain_wq_relation}
\end{equation}
For a fixed total normalized backlog, reducing $W_{\rm q}$ therefore
increases Jain's index \cite{jain1984,shi2014survey}. In particular,
$W_{\rm q}(\bm z)=0$ if and only if all normalized queues are equal,
in which case $J(\bm z)=1$.

Gini fairness measures can be obtained through a suitable  choice of
the pairwise function. The Gini
coefficient of a nonnegative vector can be written as
\begin{equation}
G(\bm z)
=
\frac{1}{NS_z}
\sum_{i<j}|z_i-z_j|, \quad S_z\triangleq\sum_{i=1}^{N}z_i.
\label{eq}
\end{equation}
Hence, choosing
\begin{equation}
\phi_{\rm G}(s)=|s|
\end{equation}
gives
\begin{equation}
W_{\rm G}(\bm z)
=
\sum_{i<j}|z_i-z_j|
=
NS_zG(\bm z).
\label{eq}
\end{equation}
Thus, for fixed $S_z$, the resulting potential is proportional to the
Gini coefficient. As the absolute value function is not differentiable at the origin and do not satisfy the conditions to choose $\phi(.)$, a
smooth approximation can be obtained using $
\phi_{{\rm G},\varepsilon}(s)
=
\sqrt{s^2+\varepsilon^2}-\varepsilon,
\qquad \varepsilon>0,
$
or
$
\phi_{{\rm G},\kappa}(s)
=
\frac{1}{\kappa}
\log\cosh(\kappa s),
\qquad \kappa>0.
\label{eq}
$
These functions approximate $|s|$ when their smoothing parameter is reduced
appropriately.

\begin{figure}[!t]
    \centering
    \includegraphics[width=0.9\columnwidth]{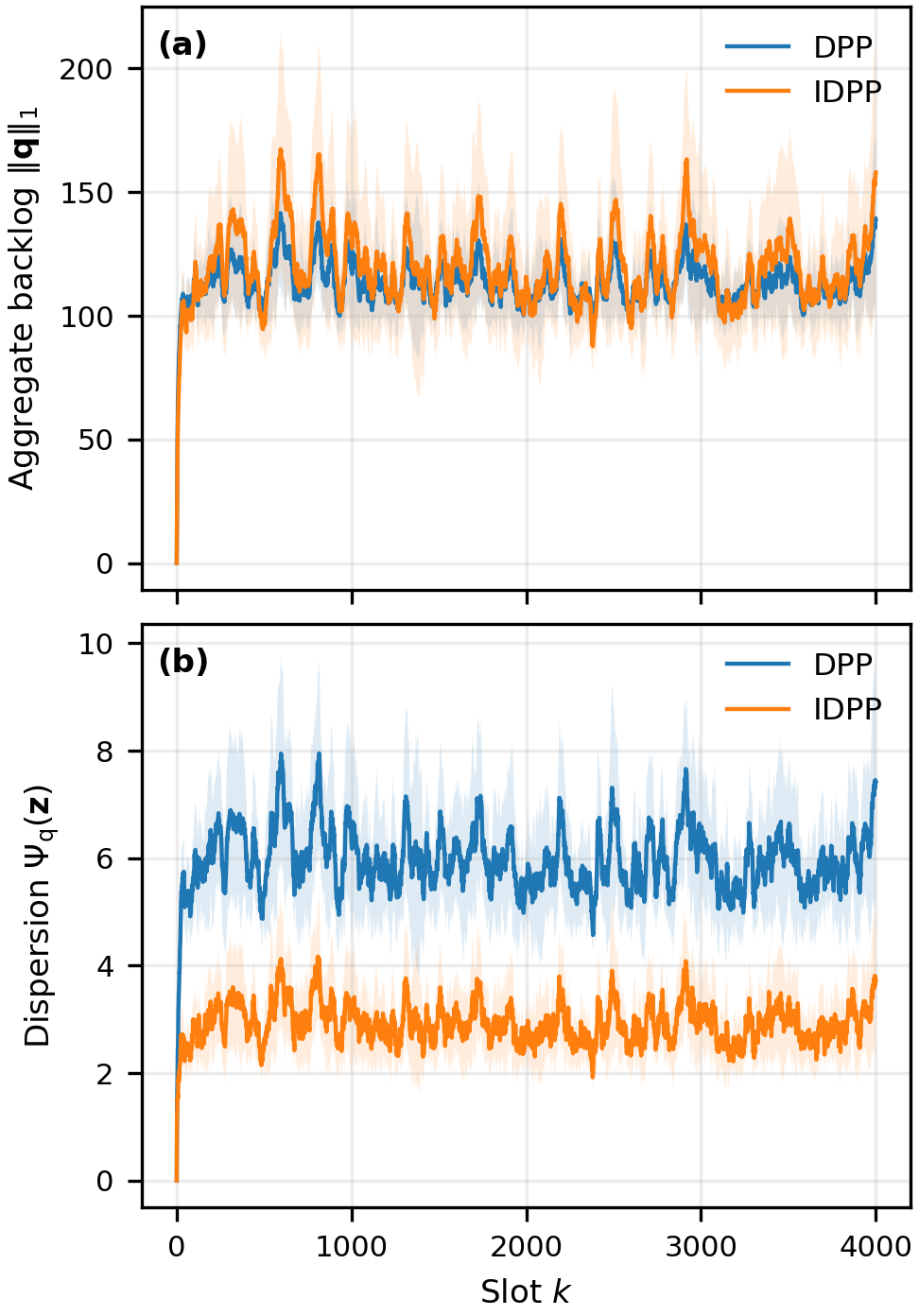}
    \vspace{-3mm}
    \caption{DPP versus quadratic IDPP with $N=20$: (a) aggregate
    backlog and (b) normalized queue dispersion. Shaded regions denote
    $95\%$ Student-$t$ confidence intervals.}
    \label{fig:sim_core}
    \vspace{-5mm}
\end{figure}

\section{Simulation Results}
\label{sec:simulation_results}
We consider $N=20$ users partitioned into two $10$-user slices,
$\mathcal S_1=\{1,\ldots,10\}$ and
$\mathcal S_2=\{11,\ldots,20\}$. The normalized-backlog vector uses
$\theta_i=12$ for slice~1 and $\theta_i=28$ for slice~2. The nominal
Poisson arrival rates satisfy $\lambda_i\in[0.56,0.65]$ for slice~1 and
$\lambda_i\in[0.80,0.98]$ for slice~2. A common two-state Markov burst
adds $0.65$ packets/slot to the slice-1 arrival rates, with off-to-on and
on-to-off probabilities $0.012$ and $0.065$. Rayleigh power gains are
exponentially distributed with means $\Omega_i\in[0.60,0.90]$ for
slice~1 and $\Omega_i\in[1.55,2.05]$ for slice~2. Unless varied, we use
$V=4$, $\eta=35$, $P_{\rm tot}=20$, $P_{i,\max}=3$,
$\mu_{i,\max}=4$, and $N_0=c_i=1$. The per-slot problem is solved using
the KKT expression in \eqref{eq:quadratic_idpp_closed_form}.

Each of the experiment is chosen to have $K=4000$ slots and the experiment is repeated over 20
independent random seeds. This is intentionally done to reduce dependence on any particular
realization of the stochastic variation in arrivals, bursts, and fading channels. For
each random seed in the experiment, the compared policies go through identical stochastic
realizations. The first 1000 slots are treated as a warm up period and
excluded from the steady-state averages because the queues are initialized
at zero. The results report the scalar metrics in terms of computed mean among the experiments with  $95\%$
confidence interval.

Fig.~\ref{fig:sim_core} shows the difference between the standard DPP
and proposed IDPP. The average aggregate backlog changes from $112.83\pm2.45$
under DPP to $118.36\pm5.05$ under IDPP, whereas the average normalized
dispersion decreases from $5.915\pm0.181$ to $2.888\pm0.115$, around
$51\%$ reduction. 

\begin{figure}[!h]
    \centering
    \includegraphics[width=0.9\columnwidth]{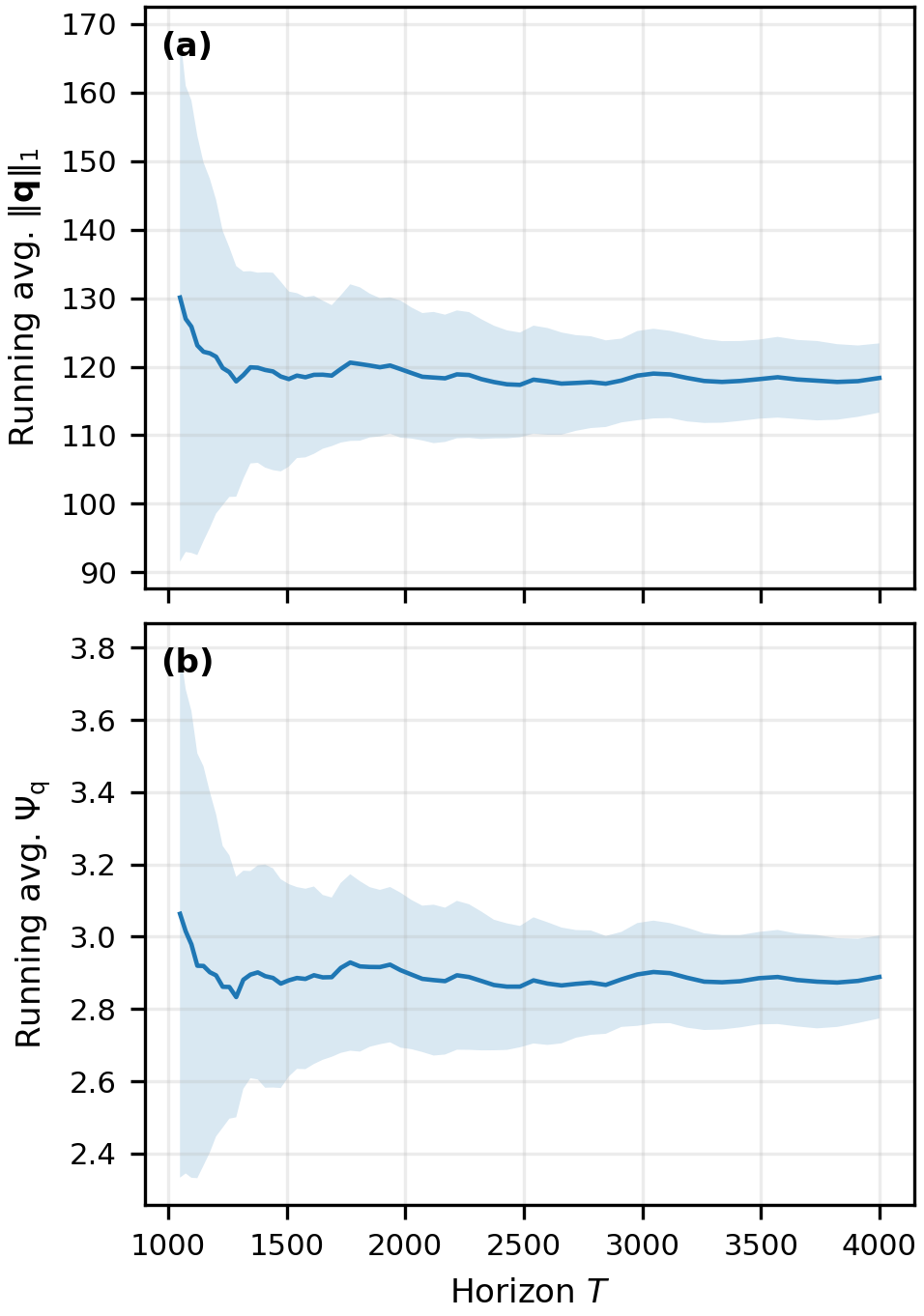}
    \vspace{-0mm}
    \caption{Empirical corroboration of
    Theorem~\ref{thm:idpp_stability}: (a) running average aggregate
    backlog and (b) running average normalized dispersion under IDPP.}
    \label{fig:sim_theorem1}
    \vspace{-0.0mm}
\end{figure}

The post transient (after 1000 slots) running averages for queue length and dispersion $\Psi(.) $is shown in Fig.~\ref{fig:sim_theorem1}. It can be observed that, both of them settle
to finite levels as the horizon grows, consistent with the strong-stability
and bounded long run dispersion conclusions of
Theorem~\ref{thm:idpp_stability}. 
\begin{figure}[!b]
    \centering
    \includegraphics[width=0.90\columnwidth]{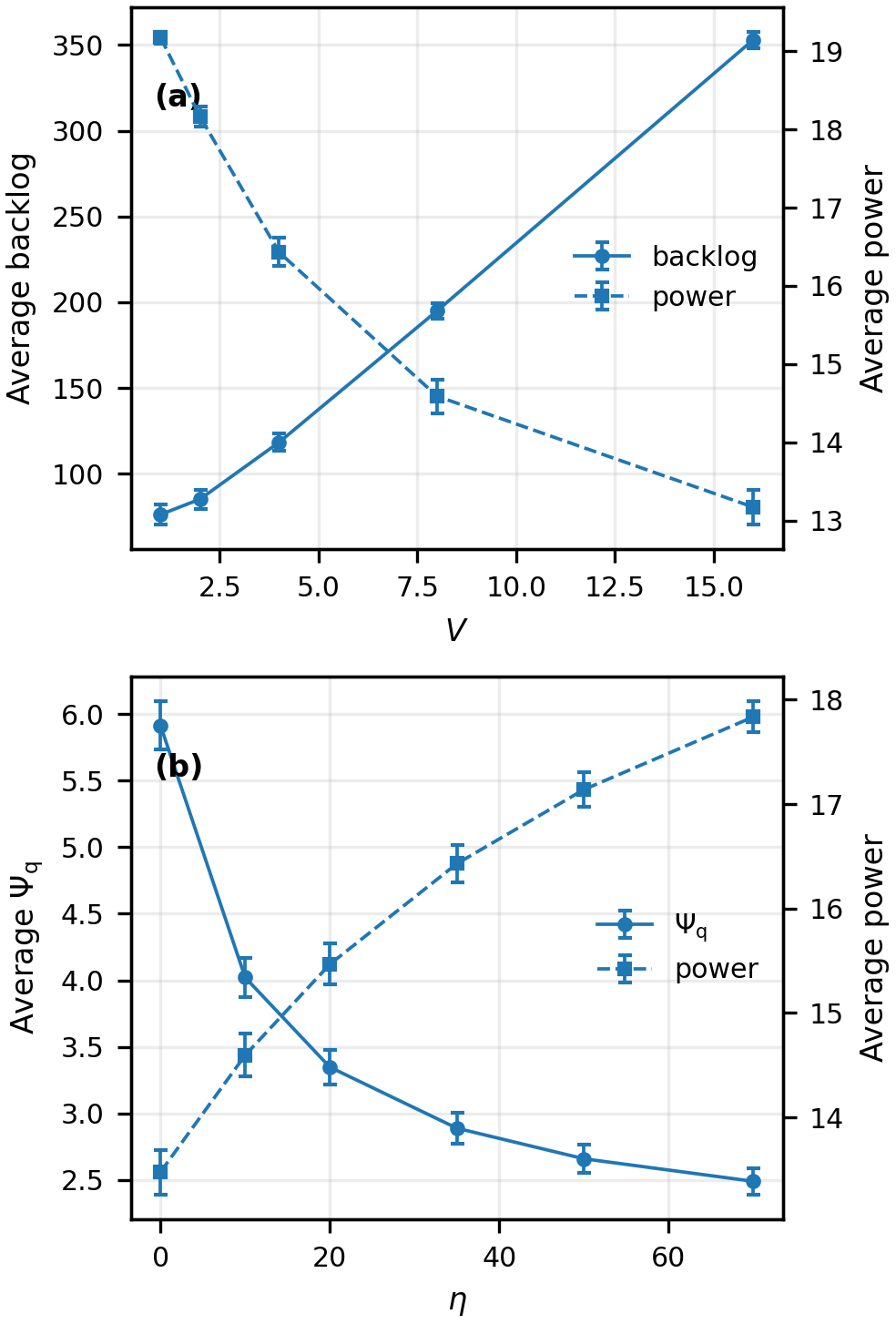}
    \vspace{-3mm}
    \caption{Parameter tradeoffs: (a) $V$ versus average backlog and
    power at fixed $\eta=35$; (b) $\eta$ versus average dispersion and
    power at fixed $V=4$.}
    \label{fig:sim_tradeoff}
    \vspace{-6mm}
\end{figure}

Fig.~\ref{fig:sim_tradeoff} confirms the separate tuning roles for the two
parameters. Increasing $V$ from $1$ to $16$ decreases average power ($O(1/V)$) from
$19.18$ to $13.17$ while increasing average backlog from $76.24$ to
$353.07$. At fixed $V=4$, increasing $\eta$ from $0$ to $70$ decreases
average dispersion from $5.915$ to $2.489$, while average power increases
from $13.48$ to $17.84$. This verifies that, in the IDPP policy, $V$ primarily controls the conventional power backlog
tradeoff, whereas $\eta$ sets the strength of queue dispersion
regularization.

\begin{figure}[!t]
    \centering
    \includegraphics[width=0.90\columnwidth]{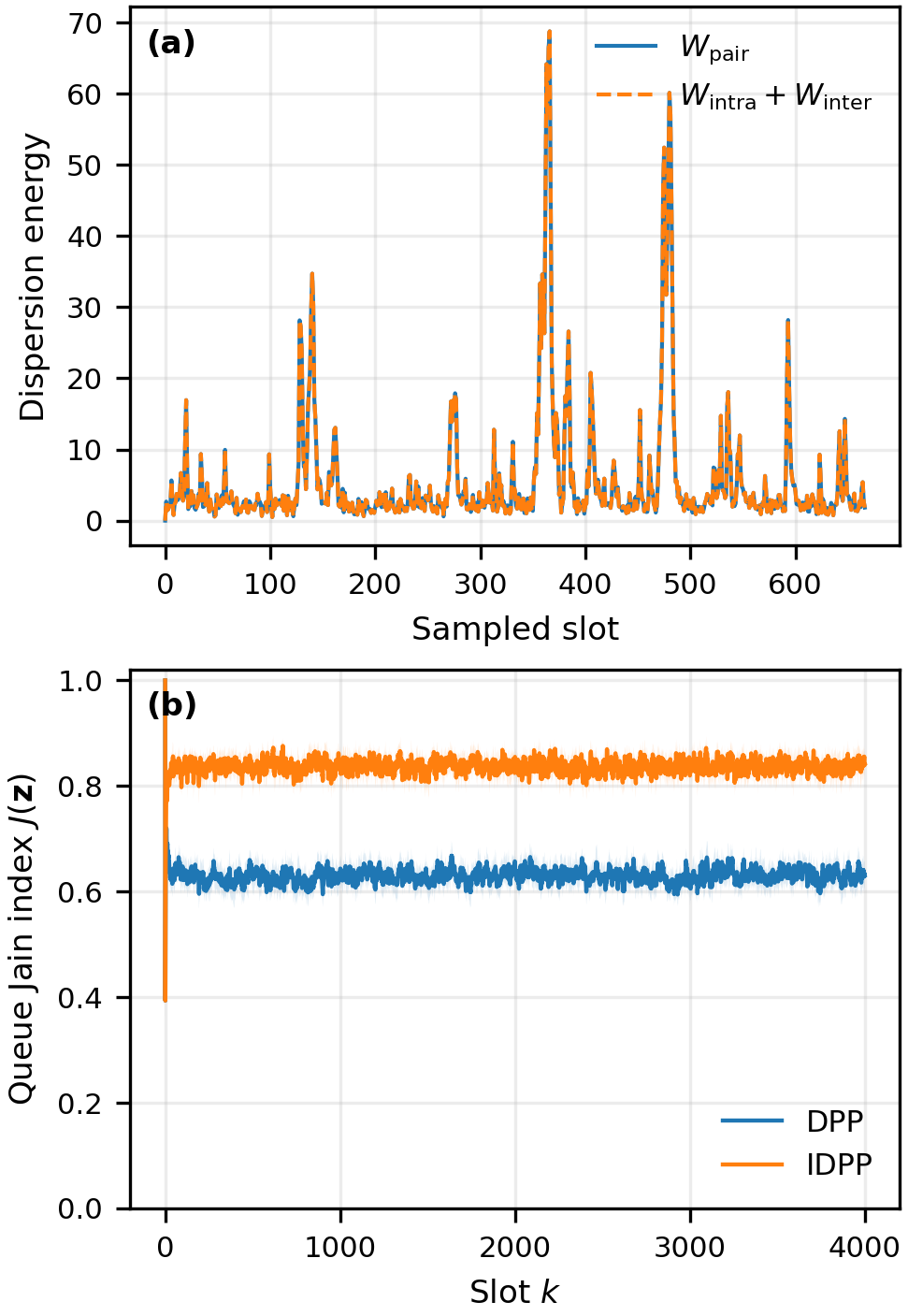}
    \vspace{-3mm}
    \caption{Inter--intra equivalence and fairness interpretation:
    (a) all-pair and inter--intra quadratic dispersion energies along the
    same trajectory; (b) Jain index of the normalized queue vector under
    DPP and IDPP.}
    \label{fig:sim_equiv_fair}
    \vspace{-3mm}
\end{figure}

Finally, Fig.~\ref{fig:sim_equiv_fair} (a) validates two equivalent forms of IDPP.
The differences between dispersion energy for the all-pair and inter-intra form of IDPP is almost negligible.

Fig.~\ref{fig:sim_equiv_fair} (b) shows the normalized queue Jain index for DPP and IDPP. It can be seen that IDPP based allocation increases the Jain index from $0.630\pm0.003$ to $0.837\pm0.001$ due to its additional capacity of decreasing dispersion.

\section{Conclusion}

Classical drift plus penalty discusses, whether the total backlog is stable and the long run average cost is near optimal, but it does not address how that backlog is distributed across different queues. The proposed IDPP fills this gap by adding a queue shape potential to the standard Lyapunov function, so that the power allocation controller has the capacity to handle both metrics.

Our results show that this extra geometric term can significantly reduce normalized queue imbalance, while preserving strong stability and the familiar 
O(1/V) cost gap under standard slack conditions. In the quadratic case, we also get a decomposition into inter-slice and intra-slice dispersion, which makes large sliced systems more tractable. The general IDPP formulations extend the quadratic idea to nonlinear potentials, and it directly relates to standard fairness metrics such as Jain’s index. 

Future work will look at uncertain network and arrival models, dynamic bandwidth slicing, richer constraint-handling and online adaptation of IDPP to dynamic traffic and topology.


\balance
\bibliographystyle{IEEEtran}
\bibliography{idpp_references}

\end{document}